# Exact Counting and Cardinality Distribution of Minimal $s–t$ Cuts in Planar and Nearly Planar Infrastructure Networks via a Tree-Decomposition Binary-Addition-Tree Algorithm

Wei-Chang Yeh

Department of Industrial Engineering and Engineering Management, National Tsing Hua University, Hsinchu 300044, Taiwan

Corresponding author: Wei-Chang Yeh, e-mail: yeh@ieee.org

## Abstract

TD-BAT, a tree-decomposition binary-addition-tree (BAT) algorithm, counts minimal $s–t$ cuts (MCs) exactly without listing them, reaching $7.2 \times 10^{32}$ in a 333-intersection Berlin district and $6.5 \times 10^{134}$ in a 3,356-node water network. Local sub-BATs enumerate source/sink labels in tree-decomposition bags; a convolution combines separator connectivity. Separate modes compute the cut-size polynomial $F_G(z)$ and an upper bound $H_G(\boldsymbol{q})$ on $s–t$ unreliability from per-link failure probabilities. TD-BAT is exact for every connected undirected network, and its counting stage takes $n \cdot 2^{O(w \log w)}$ arithmetic operations given a tree decomposition of width $w$. All available cross-method comparisons among 324 finished count runs of eight exact methods agreed; 78 of the 92 TD-BAT counts had independent confirmation. TD-BAT completed all 40 planar benchmarks, up to $6.9 \times 10^{14}$ cuts, within 4.5 s each and recorded the lowest runtime on 31 in this campaign; a frontier-state code and the Graphillion library completed 34 and 27. It completed 11 of 12 public road and water models against 5 and 6, with Berlin districts within 0.24 s. On six road districts, $H_G(\boldsymbol{q})$ under illustrative length-based failure probabilities was within 3.1% of Monte Carlo estimates. Some width-11–12 instances exceeded the computing budget.

## 1. Introduction

Road, water and power networks often have planar or nearly planar layouts [1]. Their minimal $s–t$ cuts can be exponentially numerous, making enumeration infeasible even for some networks with only a few dozen nodes. This paper presents TD-BAT, a tree-decomposition binary-addition-tree (BAT) algorithm that counts these cuts without listing them.

A minimal $s–t$ cut (MC) is an inclusion-wise minimal set of links whose failure disconnects the terminals. MCs support reliability evaluation, bounds and importance measures [2], road accessibility under closures [3], emergency-facility connections [4], source-to-demand connectivity in water systems [5, 6], and topological vulnerability in IEEE power-grid models [7]. Reliability and vulnerability assessments of such networks include the connectivity of inter-urban roads [8], cascading failures in water distribution [9] and the connectivity reliability of infrastructure networks [10]. Related cut- and path-based approaches also address minimal-path enumeration, k-out-of-n and multi-state networks, including budget- and cost-constrained reliability problems [11–17]. The count indicates whether listing the cuts is feasible. The cut-size polynomial gives the smallest cut size and the number of cuts of each size, including single links whose failure disconnects the terminals; it therefore gives the leading term of unreliability when link failures are independent, rare and equally likely. For unequal link failure probabilities, the weighted cut sum gives an upper bound on the unreliability of the terminal pair without sampling, at a cost comparable to that of one count.

Enumeration takes time linear in network size per cut [18, 19], while the original BATs test binary vectors [20, 21], an approach since extended to dynamic networks by incremental learning [22], to acyclic multistate information networks [23] and to redundancy allocation [24], a problem also solved exactly in a generalized form [25]. Decomposition methods carry boundary or frontier information [26–35], exploiting small balanced planar separators [36].

This paper makes three contributions. First, TD-BAT enumerates bag labellings with local sub-BATs and combines separator connectivity through closing and join rules. It counts each MC once in connected undirected networks with parallel links, using $n \cdot 2^{O(w \log w)}$ arithmetic operations in its counting stage, given a decomposition of width $w$. It selects the narrower min-fill or breadth-first elimination order (Sections 3.2 and 4.1–4.3).

Second, the same recurrences compute the count, cut-cardinality polynomial $F_G(z)$ and heterogeneous upper bound $H_G(\boldsymbol{q})$ on $s–t$ unreliability in separate modes (Sections 4.2 and 6.4).

Third, a reproducible comparison with seven other exact methods covers 40 planar benchmarks, closed-form families, six IEEE grids, seven road and five water models, reaching 3,356 nodes and $6.5 \times 10^{134}$ MCs. The package rebuilds the instances, runs and tables (Sections 5 and 6).

## 2. Acronyms, Notations, Nomenclatures, and Assumptions

This section lists the acronyms, notation, terms and assumptions used in the paper.

**Acronyms.** Arc-BAT, arc-based BAT; BAT, binary-addition-tree algorithm; BDD, binary decision diagram; CSE, connected-set extension; FBS, frontier-based search; MC, minimal $s$–$t$ cut; Node-BAT, node-based BAT; OOM, out of memory (state or memory limit reached); OVF, overflow (count beyond 128 bits); PS, Provan–Shier pivot method; TD-BAT, tree-decomposition binary-addition-tree algorithm; TO, time-out; TSK, method of Tsukiyama et al.; ZDD, zero-suppressed binary decision diagram.

**Notations.** Table 1 lists the notation used across sections; sets are upper-case, vectors bold and scalars italic.

**Table 1.** Notation.

| Symbol | Meaning |
| --- | --- |
| $G=(V,E)$ | Connected undirected network with node set $V$ and link (arc) set $E$ |
| $n$, $m$ | Numbers of nodes and of links, parallel links counted |
| $s$, $t$ | Source and sink terminals |
| $S$ | Source side of a bipartition, with $s \in S$ and $t \notin S$ |
| $\delta(S)$ | Set of links with exactly one end in $S$ |
| $G[S]$ | Subgraph induced by the node set $S$ |
| $C$ | A minimal $s$–$t$ cut; its size is its number of links |
| $\mathscr{C}(G,s,t)$ | Set of all minimal $s$–$t$ cuts of $G$ |
| $N(G,s,t)$ | Number of minimal $s$–$t$ cuts, Equation (1); written $N$ for short |
| $F_G(z)$, $a_j$ | Cut-cardinality polynomial, Equation (3), and its coefficient of $z^j$ |
| $\lambda$, $a_\lambda$ | Minimum cut size and number of minimum cuts |
| $q_e$, $\boldsymbol{q}$ | Failure probability of link $e$ and the vector of all $q_e$ |
| $H_G(\boldsymbol{q})$ | Heterogeneous cut sum, Equation (4) |
| $U_{st}(\boldsymbol{q})$ | $s$–$t$ unreliability, the probability that no $s$–$t$ path survives |
| $w$, $k$ | Width of the tree decomposition and largest bag size, $k=w+1$ |
| $B(v)$, $\Gamma^+(v)$ | Bag of node $v$; neighbours of $v$, in the filled graph, eliminated after $v$ |
| $\sigma$, $\sigma'$ | States: side and component of each bag node, and two closed flags |
| $\mathscr{T}$, $\Phi$ | Tables of states in Algorithm 1; $\Phi$ is the table left after the root is forgotten |
| $M(k)$, $\text{Bell}(k)$ | Bound on the states of one table, Equation (6); number of partitions of a $k$-set |
| $\tau(n,w)$ | Arithmetic-operation count of the dynamic program, Equation (7) |
| $\mu(n)$ | Bit operations to multiply two table values (Section 4.3) |
| $\Delta$ | Largest degree in the filled graph |

**Nomenclatures.** A minimum cut has the fewest links among MCs. A Join pair is a pair of states compared in Algorithm 1, and the total measures TD-BAT’s work.

**Assumptions.** The following assumptions hold throughout.

**A1.** The network $G$ is connected and undirected, with $s \neq t$; planarity is not required. Parallel links are allowed and each counts in $|C|$. Self-loops are removed on input because no MC contains one.

**A2.** For unreliability, links have independent working/failed states with failure probabilities $q_e$, and nodes never fail. Section 6 uses illustrative probabilities uncalibrated to failure records.

**A3.** Arithmetic operations have unit cost; hash-table operations take expected $O(k)$ time per key. Section 4.3 states bit and other costs separately.

## 3. Related Work and the Proposed Problem

### 3.1. Related Work

Table 2 summarises enumeration, BAT and decomposition methods for exact minimal $s$–$t$ cuts and identifies those compared in Section 6.

**Enumeration methods.** Tsukiyama et al. [18] extend a connected source side $S$ one neighbour at a time; Provan and Shier [19] branch on a neighbour’s side and prune infeasible branches. Both enumerate MCs in time linear in network size per cut; CSE omits sink-side pruning from the former. Whited, Shier and Jarvis [37] generate planar paths and cutsets in output-polynomial time, while Provan and Ball [2] compute reliability in time polynomial in the number of cuts. Work at least proportional to $N(G,s,t)$ makes these methods infeasible for the Section 6 instances with $10^{10}$–$10^{14}$ cuts.

**Complexity of counting cuts.** Counting minimum-cardinality $s$–$t$ cuts is #P-complete in general graphs [38], and $s$–$t$ reliability remains #P-complete even on planar graphs of maximum degree three [39]; this hardness has motivated approximations with error guarantees, such as model-counting estimates of $K$-terminal reliability [40]. Minimum cuts can be counted in polynomial time on planar graphs [41] and fixed-parameter time on graphs of bounded genus [42]. We know of no polynomial algorithm for counting all minimal $s$–$t$ cuts of planar graphs. Bezáková, Chambers and Fox [43] compute the partition function of terminal-separated bipartitions in bounded-treewidth graphs without requiring connected sides, thus including non-minimal cuts.

**The BAT family.** BAT [20] enumerates binary vectors by addition and tests them by path-based layered search. Arc-based BAT examines $2^m$ link-state vectors; a failed vector gives an MC if repairing any single failed link restores $s$–$t$ connectivity. Node-based BAT examines $2^{n-2}$ source-side vectors and retains connected bipartitions (Section 3.2); Yeh, Yang and Huang [21] give a recursive form with edge-node rules.

**Boundary-set and frontier methods.** Carlier and Lucet [27] evaluate $K$-terminal reliability through boundary partitions; Lucet, Manouvrier and Carlier [28] obtain linear time for bounded pathwidth. Hardy, Lucet and Limnios [29] encode the sweep as a BDD, taking $O\left(m \cdot b \cdot 2^b \cdot \text{Bell}(b)\right)$ time for maximum boundary size $b$. Kawahara et al. [34] build BDDs efficiently for networks whose vertices also fail, for which Pan et al. [44] give a variable-ordering heuristic, and Goharshady and Mohammadi [35] compute source-to-target reliability over a tree decomposition by shrinking leaf bags, in time linear in $n$ for fixed treewidth. Bienstock [26] uses planar separators [36] for $K$-terminal reliability in time exponential in $\sqrt{n}$. Kawahara et al. [30] construct subgraphs as ZDDs carrying frontier connectivity; Graphillion [45] implements this search, and Nakahata et al. [33] use it for connected partitions with minimum component sizes. Frontier counting of connected terminal-separated bipartitions is the closest competitor: Section 6 compares FBS-best, written for this task after [30], and Graphillion 2.1 [45], which constructs MCs as minimal blocking sets of all $s$–$t$ paths.

**Connected partitions and bonds.** Simon, Tittmann and Trinks [32] count connected set partitions using separating vertex sets, and their bivariate partition polynomial also records the number of edges inside the blocks, and hence the cut size of a two-block partition; connected $s$–$t$ bipartitions are the terminal-separated, two-block case. Duarte et al. [31] find largest bonds (maximum-size minimal cuts) with bag states recording side, connectivity and finished components, combined by joins over a tree decomposition at the same treewidth cost; TD-BAT uses such states to count instead of to optimise. Such states are standard [46]; planar sphere-cut decompositions restrict them to non-crossing partitions [47].

**Gap addressed by this paper.** TD-BAT uses established connectivity states [31, 46] and frontier analogues [30, 33]. Any complete enumeration of bag labellings can replace binary addition without changing the tables or complexity. These states and their treewidth cost are therefore not claimed as new. The contribution is the executable counting method for two specified terminals with explicit closing and join rules, its three output modes and the reproducible comparison (Section 1).

**Table 2.** Exact methods for minimal $s$–$t$ cuts and their use in this study.

| Method | Family | Time grows with | Compared in Section 6 |
| --- | --- | --- | --- |
| Tsukiyama et al. [18] (TSK) | Enumeration | Number of cuts | Yes, re-implemented |

| Method | Family | Time grows with | Compared in Section 6 |
| --- | --- | --- | --- |
| Provan–Shier pivot [19] (PS) | Enumeration | Number of cuts | Yes, re-implemented |
| Connected-set extension (CSE) | Enumeration | Connected source sides | Yes |
| Whited–Shier–Jarvis planar generation [37] | Enumeration | Number of cuts | No |
| Arc-based BAT [20] | BAT | $2^m$ | Yes |
| Node-based BAT [20, 21] | BAT | $2^{n-2}$ | Yes (non-recursive form) |
| Boundary-set and BDD reliability methods [27–29, 34] | Decomposition | Boundary width | No: they compute reliability, not this count |
| Frontier-based search [30, 33, 45] | Decomposition | Frontier width | Yes: FBS-best, written for this count, and Graphillion 2.1 |
| Tree-decomposition programs for reliability, bonds and connected partitions [31, 32, 35, 46] | Decomposition | Treewidth | No: they compute, optimise or count other objects |
| TD-BAT (this paper) | Tree decomposition and BAT | Decomposition width and Join work | Yes |

### 3.2. Proposed Problem

Let $G=(V,E)$ have $n$ nodes, $m$ links and terminals $s$ and $t$, under Assumption A1. For $S \subseteq V$, $\delta(S)$ contains the links with exactly one end in $S$.

**Problem P1: exact counting of minimal cuts.** Determine the exact number of MCs without listing them:

$$N(G,s,t)=|\mathscr{C}(G,s,t)|, \mathscr{C}(G,s,t)=\{C \subseteq E : C \text{ is a minimal } s-t \text{ cut of } G\}. \tag{1}$$

An MC $C$ leaves exactly two connected components: with a third, a cut link could be restored without reconnecting the terminals. Its source component is $S$, so $C=\delta(S)$. Conversely, when $s \in S$, $t \notin S$ and both $G[S]$ and $G[V-S]$ are connected, restoring any crossing link reconnects the terminals. Thus MCs correspond one-to-one to connected bipartitions, as used by node-based BAT [21] and Tsukiyama et al. [18]:

$$N(G,s,t)=|\{S \subseteq V : s \in S, t \notin S, G[S] \text{ and } G[V-S] \text{ connected}\}|. \tag{2}$$

**Problem P2: cut-size distribution and heterogeneous unreliability bound.** Determine the cut-size distribution, represented exactly by the cardinality polynomial

$$F_G(z)=\sum_{C \in \mathscr{C}(G,s,t)} z^{|C|}=\sum_{j \geq 1} a_j z^j, \tag{3}$$

where $a_j$ counts MCs with $j$ links, $N(G,s,t)=F_G(1)$, and the minimum cut size $\lambda$ is the smallest $j$ with $a_j>0$. For independent link failures with probabilities $\boldsymbol{q}=(q_e)_{e\in E}$, the weighted cut sum is

$$H_G(\boldsymbol{q})=\sum_{C\in\mathscr{C}(G,s,t)}\prod_{e\in C}q_e. \tag{4}$$

The union bound over MC failure events bounds the $s$–$t$ unreliability:

$$U_{st}(\boldsymbol{q})\le\min\{1,H_G(\boldsymbol{q})\}. \tag{5}$$

Only overlaps between MC failure events cause the gap; these are higher order when the $q_e$ are small. Also $H_G(1,\ldots,1)=N(G,s,t)$ and $H_G(z,\ldots,z)=F_G(z)$.

In a plane embedding of $G$, MCs correspond to simple dual cycles separating $s$ and $t$, including loops for bridges and 2-cycles for two-link cuts. Each crosses every path between the terminals an odd number of times. For terminals sharing a face, a helper line splits it and turns these cycles into dual paths. Their number can grow exponentially with $n$.

For the bridge network of Figure 1(a), $s=1$, $t=4$, and the helper line splits the outer face $o$ into $o^+$ and $o^-$. Table 3 lists the dual paths, each crossing an MC.

**Table 3.** Minimal $s$–$t$ cuts of the bridge network as face paths (Figure 1(a)).

| Face path | Links crossed (minimal cut) |
| --- | --- |
| $o^+-f_1-o^-$ | $\{e_1,e_2\}$ |
| $o^+-f_1-f_2-o^-$ | $\{e_1,e_3,e_5\}$ |
| $o^+-f_2-f_1-o^-$ | $\{e_2,e_3,e_4\}$ |
| $o^+-f_2-o^-$ | $\{e_4,e_5\}$ |

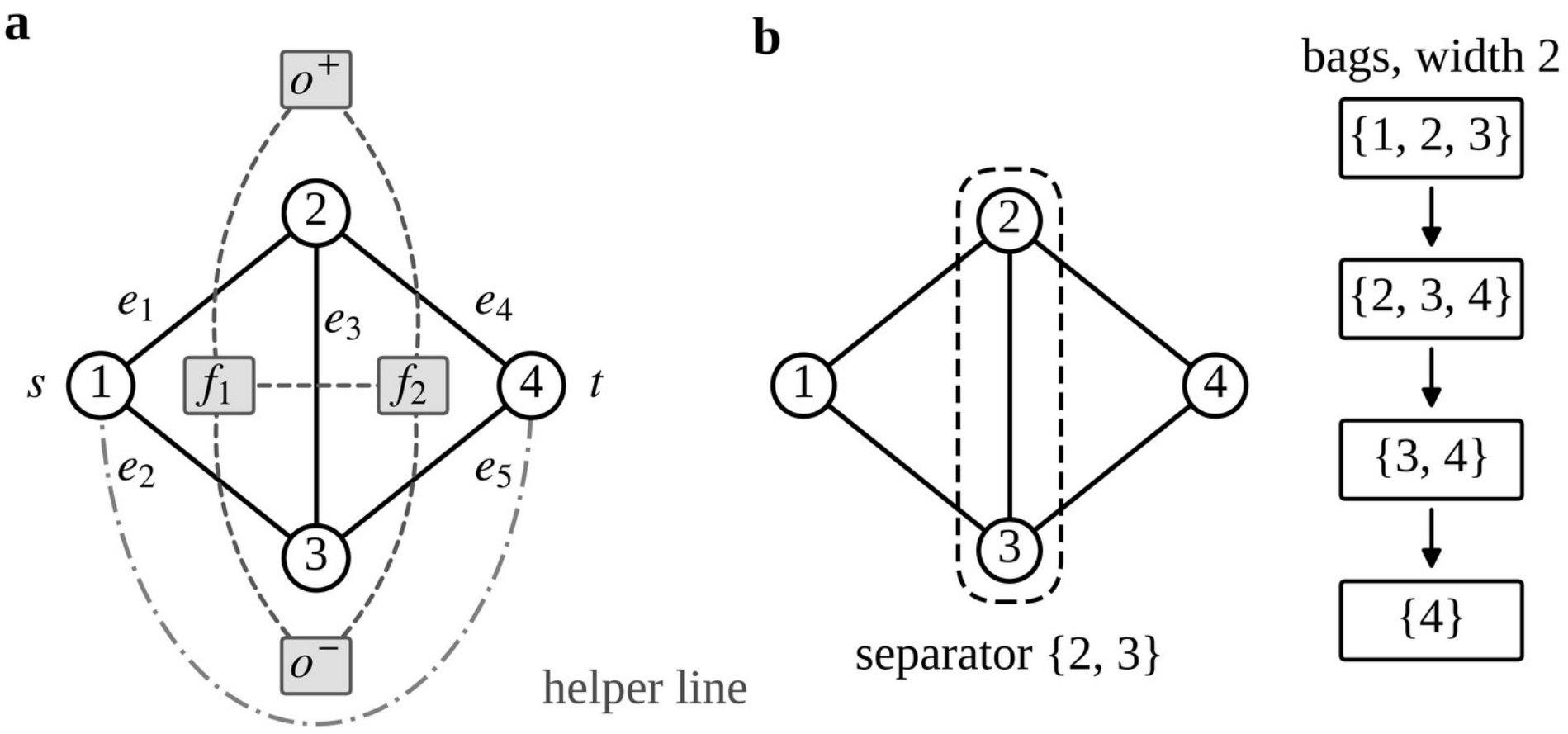

**Figure 1.** The bridge network with $s=1$ and $t=4$. (a) Planar drawing with links $e_1$–$e_5$, inner faces $f_1$ and $f_2$, and the parts $o^+$ and $o^-$ into which a helper line from $s$ to $t$ splits the outer face; each dashed dual path from $o^+$ to $o^-$ crosses the links of one minimal cut (Table 3). (b) The separator $\{2,3\}$ and the chain of bags of TD-BAT for the elimination order 1, 2, 3, 4 (Section 4.4).

In Figure 1(b), removing nodes 2 and 3 separates $s$ from $t$. Planar $n$-node graphs admit balanced separators of $O(\sqrt{n})$ nodes and decompositions of width $O(\sqrt{n})$ [36]. These need not separate prescribed terminals while excluding both: with $s$ and $t$ as hubs in $K_{2,h}$, all $h$ other nodes must be removed despite treewidth 2. TD-BAT is exponential in its chosen width (Section 4.3); min-fill does not guarantee the planar bound. Section 4.4 works through the bridge example.

## 4. Proposed Method: The Tree-Decomposition BAT

To solve Problems P1 and P2, TD-BAT represents the connected bipartitions $(S, V-S)$ of Equation (2) through bag states and combines them using separator connectivity.

### 4.1. Bags, States, and the Closing and Join Rules

For an elimination order, the bag at $v$ is $B(v)=\{v\}\cup\Gamma^+(v)$, where $\Gamma^+(v)$ contains its later neighbours in the filled graph. Its parent is the earliest-eliminated node of $\Gamma^+(v)$, and the maximum $|\Gamma^+(v)|$ is the width $w$. TD-BAT keeps the narrower of min-fill and breadth-first orders (Section 5.2).

The sub-BAT enumerates each bag’s S/T labellings, initially assigning each node its own component. A child $c$ returns a table on $B(c)$. Forget applies the original links from $c$ to $\Gamma^+(c)$ and removes node $c$ under the closing rule, leaving a table on $\Gamma^+(c)$, a subset of the parent bag that separates the child’s subtree from the remaining network. Join combines states whose shared-node labels agree, merges their partitions, multiplies their values and sums the results. Fill-in edges enlarge bags but never merge components.

Processed nodes with unprocessed neighbours form the boundary. A state $\sigma$ records each boundary node’s side and component in the processed subgraph of that side, plus closed flags for S and T. Canonical component numbering allows identical states to merge by adding their values.

A component closes when its last boundary node is forgotten, after all incident links have been applied. Closing is allowed only if its side has no other boundary node and was not previously closed; otherwise the state is discarded. A closed side admits no later nodes. At the root, only states with both sides closed contribute, representing connected $G[S]$ and $G[V-S]$.

States $\sigma$ and $\sigma'$ can join only if their shared-node labels agree and their closed flags satisfy Table 4. Apply these rules independently to S and T; the joined flags are their union.

**Table 4.** Join rules for the S side of a bag state $\sigma$ and a child state $\sigma'$.

| Bag state $\sigma$ | Child state $\sigma'$ | Join |
| --- | --- | --- |
| S closed | S closed | Reject: two S components |
| S open, with S nodes in the bag | S closed | Reject: the closed component can never meet those nodes |
| S open, with no S node in the bag | S closed | Accept; the joined state has S closed |
| S closed (so no S node in the bag) | S open (so no S node below the child either) | Accept |
| S open | S open | Accept; merge the S partitions along shared nodes |

## 4.2. Algorithm and Its Three Modes

In Algorithm 1, Count builds bag tables in post-order, Forget applies links and the closing rule, and Join enforces Table 4. State values are counts, polynomials in $z$, or real numbers in count, poly, or weight mode, respectively; only the initial value and line 11 differ.

Poly mode stores a polynomial in $z$ for each state. Forget multiplies it by $z$ for each crossing link, Join multiplies polynomials, and merging states adds them. Since each link is applied once, each labelling contributes $z^{|\delta(S)|}$, giving $F_G(z)$.

Weight mode stores one long double per state and multiplies it by $q_e$ for each crossing link $e$. The same combination rules compute $H_G(\boldsymbol{q})$ in Equation (4), giving the bound in Equation (5) under Assumption A2. Floating-point results are not certified; certification would require interval arithmetic.

**Algorithm 1.** TD-BAT$(G, s, t)$

**Input:** a network $G = (V, E)$ satisfying Assumption A1, with terminals $s \neq t$; the mode (count, poly or weight); the probabilities $q_e$ in weight mode; a time limit and a state limit.

**Output:** $N(G, s, t)$, $F_G(z)$ or $H_G(\boldsymbol{q})$; or status TO or OOM when the time limit or the state limit is reached (checked inside the loops of lines 4, 8 and 16 and on every insertion into a table).

1 compute a min-fill and a breadth-first elimination order and keep the narrower; **for each** node $v$: $B(v) \leftarrow \{v\} \cup \Gamma^{+}(v)$ and parent$(v) \leftarrow$ the earliest-eliminated node of $\Gamma^{+}(v)$

2 $\Phi \leftarrow$ Forget(Count$(\text{root})$, root), where root is the last node of the order

3 **return** the sum of the values of the states of $\Phi$ with both sides closed

**procedure** Count$(v)$ (post-order on an explicit stack)

4 $\mathcal{T} \leftarrow$ SubBAT$(B(v))$: binary addition over the S/T labels of $B(v)$ with $s$ on S and $t$ on T; every node its own component; value 1

5 **for each** child $c$ of $v$ **do**

6  $\mathcal{T} \leftarrow \text{Join}(\mathcal{T}, \text{Forget}(\text{Count}(c), c))$

7 **return** $\mathcal{T}$

**procedure** Forget$(\mathcal{T}, c)$

8 **for each** state $\sigma$ of $\mathcal{T}$ **do**

9  **for each** link $(c, u)$ of $G$ with $u \in \Gamma^{+}(c)$ **do**

10   **if** $c$ and $u$ are on the same side **then** merge their components

11   **else** value$(\sigma) \leftarrow z \cdot$value$(\sigma)$ in poly mode, or $q_{cu} \cdot$value$(\sigma)$ in weight mode

12  **if** no other bag node is in the component of $c$ **then** (closing rule)

13   **if** the side of $c$ has another bag node or is already closed **then** discard $\sigma$

14   **else** set the side of $c$ closed

15  drop $c$, renumber the components, and add value$(\sigma)$ to the resulting state

**procedure** Join$(\mathcal{T}_B, \mathcal{T}_C)$

16 **for each** pair $\sigma \in \mathcal{T}_B$, $\sigma' \in \mathcal{T}_C$ whose sides agree on the nodes of $\sigma'$ **do**

17  **if** a side is closed in both, or closed in one while the other has a node of that side in the bag **then** reject the pair (Table 4)

18  merge the partitions along the shared nodes; flags $\leftarrow$ flags$(\sigma)$ **or** flags$(\sigma')$

19  add value$(\sigma) \cdot$value$(\sigma')$ to the merged state

### 4.3. Correctness and Computational Cost

Each original link is applied exactly once, when its earlier-eliminated endpoint is forgotten; its later endpoint is still in the bag [46]. Fill-in edges affect only the decomposition. Each table entry aggregates all admissible partial labellings with the recorded boundary connectivity and closed-side flags; initialization, Forget and Join each preserve this interpretation, so it holds for every table that the algorithm builds. Starting from the sub-BAT labellings, Forget therefore maintains each side’s connectivity correctly. Its closing rule rejects exactly the partial labellings whose side would contain a finished component and another component, or a second finished component; otherwise the closed flag records that the side can no longer grow.

Different child subtrees have disjoint interior nodes and applied original links. Each combined labelling therefore has a unique restriction to the parent bag and its children, agreeing on shared nodes. Join merges their component partitions and rejects closed-side conflicts according to Table 4. Multiplication counts every compatible combination once; adding equal resulting states combines labellings without duplicating them.

After the root is forgotten, states with both closed flags set represent labellings with both sides connected, $s \in S$ and $t \notin S$. These labellings correspond one-to-one with minimal cuts (Section 3.2), giving $N(G, s, t)$ and, in poly mode, $F_G(z)$, because every crossing link contributes one factor of $z$. This reasoning applies to all connected undirected networks, including parallel links, and does not require planarity.

**Cost of the dynamic program.** Let $k = w + 1$ be the largest bag size. A state gives each bag node a side and a block of a partition of that side, plus two flags, so a table holds at most

$$M(k) = 4 \cdot 2^k \cdot \mathrm{Bell}(k) \tag{6}$$

states, where $\mathrm{Bell}(k) = 2^{\Theta(k \log k)}$ counts partitions. Sub-BAT enumerates $2^k$ labellings; Forget costs $O(k^2)$ per state, and Join examines at most $M(k)^2$ state pairs at $O(k^2)$ per pair. With $n$ bags, the total is

$$\tau(n, w) = O\left(n \cdot k^2 \cdot M(k)^2\right) = n \cdot 2^{O(w \log w)} \tag{7}$$

arithmetic operations, given the decomposition. Integer arithmetic is treated as unit cost here (Assumption A3); bit and preprocessing costs are separate.

Min-fill preprocessing costs $O(n \Delta^3)$ expected hash operations plus $O(n \Delta^2 \log n)$ for the priority queue; the breadth-first alternative is simulated only up to the min-fill width. State hashing costs expected $O(k)$ per key. Counts need at most $n - 1$ bits: if multiplying such integers costs $\mu(n)$ bit operations, the dynamic program’s bit cost is $O\left(n \cdot k^2 \cdot M(k)^2 \cdot \mu(n)\right)$. The code uses 128-bit integers for $n \leq 126$ and arbitrary precision beyond. Poly mode stores at most $m+1$ coefficients of at most $n-1$ bits, multiplying memory by $O(m)$ and Join time by $O(m^2)$ coefficient products; weight mode stores one long double. Input and parallel-link aggregation cost $O(m)$ expected time, which must be accounted for separately from $n$ and $w$. Parallel links are merged on input into one link that keeps its multiplicity: in poly mode a merged link between the two sides contributes $z$ raised to its multiplicity, and in weight mode the product of the failure probabilities of its parallel links; count mode is unaffected. Memory is $O(k \cdot M(k))$ per table, multiplied by the value-storage and post-order stack-depth factors.

Planar graphs admit decompositions with $w=O(\sqrt{n})$ [36], but the min-fill and breadth-first heuristics need not attain this width. Section 6 therefore reports the widths obtained and the number of Join pairs.

### 4.4. Worked Example on the Bridge Network

The bridge network of Figure 1 has $s=1$, $t=4$, and links $e_1=(1,2)$, $e_2=(1,3)$, $e_3=(2,3)$, $e_4=(2,4)$ and $e_5=(3,4)$. Table 5 follows the four labellings through seven steps. Labels $S_1$, $T_1$ and $T_2$ identify components; “S closed” excludes all later nodes from S.

**Steps 1–2.** Order 1, 2, 3, 4 produces bags $B(1)=\{1,2,3\}$, $B(2)=\{2,3,4\}$, $B(3)=\{3,4\}$ and $B(4)=\{4\}$, with width $w=2$ and first separator $\{2,3\}$. Fix $1=s$ on S and enumerate $\boldsymbol{y}=(y_2,y_3)$ by binary addition $\boldsymbol{y} \leftarrow \boldsymbol{y}+1$ as 00, 01, 10 and 11 (1 denotes S).

**Steps 3–5.** Apply $e_1$ and $e_2$ and forget node 1; S closes in row 00 because nodes 2 and 3 are on T. Node $4=t$ enters on T when joining bag $\{2,3,4\}$; matching on $\{2,3\}$ gives each row one compatible labelling. Next apply $e_3$ and $e_4$ and forget node 2. Row 00 merges nodes 2, 3 and 4 into one T component, while row 10 closes S when component $\{1,2\}$ leaves the bag.

**Steps 6–7.** Applying $e_5$ and forgetting node 3 closes S in rows 01 and 11. All four rows merge into state (S closed, 4: $T_1$) with count $1+1+1+1=4$. Forgetting root 4 closes T, giving $N=4$; the cuts in Table 5 match Table 3.

**Table 5.** States of the four labellings of the bridge network after each step of TD-BAT (Section 4.4); $\boldsymbol{y} = (y_2, y_3)$ gives the sides of nodes 2 and 3, with 1 meaning S.

| $\boldsymbol{y}$ | Step 2: sub-BAT | Step 3: forget 1 ($e_1$, $e_2$) | Step 4: join, 4 on T | Step 5: forget 2 ($e_3$, $e_4$) | Step 6: forget 3 ($e_5$) | Minimal cut |
| --- | --- | --- | --- | --- | --- | --- |
| 00 | 1: S, 2: T, 3: T | S closed; 2: $T_1$, 3: $T_2$ | S closed; 2: $T_1$, 3: $T_2$, 4: $T_3$ | S closed; 3: $T_1$, 4: $T_1$ | S closed; 4: $T_1$ | $\{e_1, e_2\}$ |
| 01 | 1: S, 2: T, 3: S | 2: $T_1$, 3: $S_1$ | 2: $T_1$, 3: $S_1$, 4: $T_2$ | 3: $S_1$, 4: $T_1$ | S closed; 4: $T_1$ | $\{e_1, e_3, e_5\}$ |
| 10 | 1: S, 2: S, 3: T | 2: $S_1$, 3: $T_1$ | 2: $S_1$, 3: $T_1$, 4: $T_2$ | S closed; 3: $T_1$, 4: $T_2$ | S closed; 4: $T_1$ | $\{e_2, e_3, e_4\}$ |
| 11 | 1: S, 2: S, 3: S | 2: $S_1$, 3: $S_1$ | 2: $S_1$, 3: $S_1$, 4: $T_1$ | 3: $S_1$, 4: $T_1$ | S closed; 4: $T_1$ | $\{e_4, e_5\}$ |

Merging equal states keeps the tables small: on the 60-node Delaunay network of Set A with the most cuts, at most 506,793 states per table carry $6.9 \times 10^{14}$ labellings. On the bridge, arc-based and node-based BAT reach the four cuts after $2^5 = 32$ and $2^2 = 4$ vectors, respectively.

In poly mode, each crossing link contributes $z$, giving $F_G(z) = 2z^2 + 2z^3$: two two-link cuts and two three-link cuts.

## 5. Experimental Design

Eight methods are compared by completion status and runtime across five network sets; width, Join work and states per table diagnose cost, while poly and weight outputs assess the reliability information obtained.

### 5.1. Test Networks

**Set A, the main benchmark.** All 40 networks in four families (Table 6) were checked for planarity and connectivity. In a $g \times g$ grid, terminals $s$, $t$ occupy opposite corners $(0, 0)$, $(g-1, g-1)$; triangulation adds $(i, j)$–$(i+1, j+1)$ diagonals parallel to $s$–$t$; reversing them changes the counts. Other networks use maximum-hop-distance terminals. Random instances use seed $20261125 + 1000n + r$ for replicate $r = 0, 1, 2$.

**Table 6.** The four families of Set A.

| Family | Construction | Sizes | Networks |
| --- | --- | --- | --- |
| Grid | $g \times g$ square grid, $s$ and $t$ at opposite corners | $g = 4$–8 ($n = 16$–64) | 5 |
| Triangulated grid | $g \times g$ grid with one diagonal per square, corners as $s$ and $t$ | $g = 4$–8 | 5 |
| Delaunay | Delaunay triangulation of $n$ uniform random points in the unit square ($m \approx 2.6\,n$) | $n = 20$, 30, 40, 50, 60; 3 seeds each | 15 |
| Sparse Delaunay | The same triangulation with random links deleted, keeping connectivity, down to $m = 1.5\,n$ | $n = 20$–60; 3 seeds each | 15 |

**Set B, closed forms.** Paths $P_n$ ($N = n - 1$), cycles $C_n$ with the terminals at distance $d$ ($N = d(n - d)$), complete graphs $K_n$ ($N = 2^{n-2}$), $K_{2,h}$ with $s$ and $t$ as the two hubs ($N = 2^h$), random recursive trees ($N$ equal to the $s$–$t$ distance), and ladders $P_2 \times P_\ell$ with $s$ and $t$ at opposite corners ($N = \ell^2$, verified by exhaustive enumeration for $\ell \le 13$): 13 networks with $n \le 64$ and the bridge network of Figure 1 ($N = 4$), and 12 with $n = 100$–10,000.

**Set C, larger planar networks.** Square grids with $g = 9$–15; Delaunay triangulations with $n = 70$, 80 and 100; and sparse Delaunay networks with $n = 100$ and 200 (three each) and $n = 500$ (one), generated as in Set A.

**Set D, power-grid topologies.** The IEEE 14-, 30-, 39-, 57-, 118- and 300-bus systems from MATPOWER [7], with parallel branches merged. The 57- and 300-bus systems are not planar.

**Set E, public road and water models.** Seven Transportation Networks for Research road models [48] cover Sioux Falls, Eastern Massachusetts, four Berlin districts and Anaheim. Zone centroids and connector links were removed, and opposite directions merged. Five EPANET water models [49] comprise Net1–Net3, distributed with EPANET and WNTR [6], plus KY10 and Net6. Pipes, pumps and valves are links; closed pipes were removed and parallel pipes retained. Only topology is analysed, without traffic, hydraulic or power-flow models. Weight mode uses $q_e = 1 - \exp(-\theta L_e)$ from length $L_e$, choosing $\theta$ so a median-length link has $q_e = 0.01$; pumps and valves without lengths receive 0.01. These independent failures are illustrative, not calibrated on failure records.

**Terminals.** Double-sweep breadth-first search selects terminals in Sets C and D and Set E roads. It falls 1–5 hops short of the diameter on nine networks: Prenzlauerberg, Tiergarten, Anaheim, 80-node Delaunay, three sparse Delaunay networks, and IEEE 39- and 57-bus systems. Water terminals are the first reservoir $s$ and a node $t$ at maximum hop distance from it.

### 5.2. Methods and Implementation

The eight methods are TD-BAT, frontier codes FBS-best and Graphillion, TSK [18], PS [19], CSE, plain node-based BAT and arc-based BAT [20]; the last five are the baselines.

TD-BAT uses the narrower min-fill or breadth-first order, preferring min-fill on ties. Breadth-first was chosen only for square grids with $g=7$–$11$. Timings include both orders.

FBS-best is a custom frontier-state counter following Kawahara et al. [30], not a ZDD library. It compares the full frontier widths induced by breadth-first and depth-first vertex orders from $s$ and TD-BAT’s min-fill order, selecting the narrowest (ties in that order). It selected 74 breadth-first, 12 depth-first and 9 min-fill orders ($K_{2,h}$ and ladders). The separate min-fill call took at most 18 ms and is excluded from its times.

Graphillion 2.1 [45] uses one thread and its default edge order to construct the ZDD of all $s$–$t$ paths, then count minimal blocking sets, $N=\left|\text{paths}(s,t).\text{blocking}().\text{minimal}()\right|$. These runs merge parallel links, preserving counts; multigraph runs return no $F_G(z)$. Timings include universe construction through counting in a separate process limited to 6 GB of address space.

**Data structures and arithmetic.** TD-BAT and FBS-best use adjacency lists. The baselines use 64-bit node masks and ran on Set A only; TSK, PS, CSE and node-based BAT increment a counter per cut. TD-BAT uses 128-bit integers for $n \le 126$, arbitrary precision otherwise; FBS-best stops with OVF before 128-bit overflow; Graphillion uses arbitrary-precision Python integers. C++17 builds used g++ 13.3 at -O2, adding -march=native for the five baselines. Graphillion 2.1 was built from source with that compiler for Python 3.13.

**AI assistance.** Claude (Anthropic), a generative AI assistant, assisted with the scripting of the codes and of the scripts that produce the tables and figures. The author reviewed the code, which was validated by the controls of Section 5.3. Figures 1–3 and the result tables are produced by scripts in the package, Figures 2 and 3 and the tables directly from the per-run CSV files.

### 5.3. Protocol and Correctness Controls

**One campaign.** All Section 6 results come from run_v4.sh and run_weight_v4.sh, taking 1 h 38 min on an Intel Xeon at 2.30 GHz with 2 cores and 8 GB memory. Methods ran sequentially, each on one core.

**Limits.** Budgets were 30 s per method and network on Set A, 120 s on Sets B–E, $2 \times 10^7$ states per TD-BAT or FBS-best table, and 6 GB address space for Graphillion. Both C++ codes check time periodically inside loops; state checks follow each TD-BAT insertion or FBS-best edge layer. Stopped runs took at most 123.5 s (TD-BAT) and 124.0 s (FBS-best), and one stopped FBS-best table reached $2.1 \times 10^7$ states. No finished run exceeded either limit. Graphillion’s parent process enforced its time limit.

**Status codes and skip rules.** OK means completion; TO, time limit; OOM, state or memory limit; OVF, count beyond 128 bits; SKIP, not started under predefined rules. Set A’s shipped list records 90 skips: enumeration when known counts predict more than 90 s at the measured $7 \times 7$ grid speed (all such counts at least $1.8 \times 10^9$), arc-based BAT when $m > 30$, and node-based BAT when $n > 32$. Set C is visited by family, size and replicate; after a failure, that method skips larger family members, but same-size replicates still run. SKIP is not a measured failure.

**Timing.** Each run was timed once. Gaps below about 1 ms and times below about 0.1 ms are within timer and system noise.

**Correctness controls.** Finished counts were compared across methods and with each polynomial’s $F_G(1)$. $F_G(z)$ was checked against enumeration of all node bipartitions on 18 Set A–B networks with $n \le 26$, and $F_G(q)$ against exact unreliability on three networks. All modes were checked by enumeration on 120 random multigraphs with cut vertices, parallel links and self-loops ($n \le 13$). Weight mode required $\left|H - H_{\text{brute}}\right| \le 10^{-12} \cdot \max\{1, H_{\text{brute}}\}$, an absolute tolerance below 1 and relative above. Graphillion and TD-BAT counts and full distributions were checked on five networks before the campaign. Set E compares $H_G(\boldsymbol{q})$ with $U_{st}(\boldsymbol{q})$ from $10^6$ Monte Carlo samples.

## 6. Results

TD-BAT counted all 40 Set A networks within 4.5 s each and all Sets B–E instances of width 10 or less. All available cross-method comparisons among the 324 finished count runs agreed (Section 6.1), and $F_G(1)$ matched the count for all 90 polynomials.

### 6.1. Exactness and Coverage of the Eight Methods

Table 7 gives the status of every run of the eight methods on Set A and the largest count that each method finished.

**Table 7.** Status of the runs of the eight methods on the 40 networks of Set A.

| Method | OK | TO | OOM | SKIP | Largest count finished |
| --- | --- | --- | --- | --- | --- |
| TD-BAT | 40 | 0 | 0 | 0 | $6.9 \times 10^{14}$ |
| FBS-best | 34 | 6 | 0 | 0 | $1.1 \times 10^{12}$ |
| Graphillion | 27 | 12 | 1 | 0 | $3.0 \times 10^8$ |
| TSK | 28 | 2 | 0 | 10 | $1.2 \times 10^8$ |
| PS | 27 | 3 | 0 | 10 | $1.2 \times 10^7$ |

| Method | OK | TO | OOM | SKIP | Largest count finished |
| --- | --- | --- | --- | --- | --- |
| CSE | 21 | 9 | 0 | 10 | $1.2 \times 10^{7}$ |
| Node-BAT | 16 | 0 | 0 | 24 | $1.2 \times 10^{7}$ |
| Arc-BAT | 1 | 3 | 0 | 36 | 348 |

Note: OK, finished; TO, stopped at the 30 s limit; OOM, stopped by the state or memory limit; SKIP, not started under the rules of Section 5.3. No run on Set A ended with OVF.

Independent methods confirmed 34 Set A counts, up to $1.1 \times 10^{12}$, or 28 excluding frontier codes. Six Delaunay triangulations ($7.6 \times 10^{9}$–$6.9 \times 10^{14}$ cuts) rely on TD-BAT and the checks below. Across Sets A–E, 78 of 92 counts have independent confirmation, including Graphillion’s $2.7 \times 10^{300}$ cuts on $K_{2,998}$ and $1.5 \times 10^{21}$ on a 200-node sparse Delaunay network.

**Checks of exactness.** All 26 Set B counts matched closed forms, spanning 4 cuts (bridge) to $2^{998} \approx 2.7 \times 10^{300}$ ($K_{2,998}$, two states per table, 6.6 ms), and $n=4$ to $n=10,000$ (random tree, 37 ms). All 18 polynomial tests matched coefficient by coefficient, and all 120 multigraph tests passed with the weight tolerance of Section 5.3. Graphillion independently matched counts and full distributions on the bridge, $4 \times 4$ square and triangulated grids, IEEE 118-bus ($1.8 \times 10^{12}$ cuts) and EPANET Net2.

## 6.2. Running Time on the Planar Benchmark

In Figure 2, enumeration and node-based BAT times rise with cut count toward 30 s. Graphillion rises more slowly but finishes no Set A instance beyond $3.0 \times 10^{8}$ cuts. TD-BAT and FBS-best avoid work proportional to cut count; FBS-best depends on frontier width.

Table 8 combines median finished-replicate times and unfinished statuses by family and size. Arc-based BAT, which finished only the $4 \times 4$ square grid, is omitted.

**Table 8.** Median time per family and size on Set A.

| Family | Size | Nets | MCs (median) | Width | TD-BAT | FBS-best | Graphillion | TSK | PS | CSE | Node-BAT |
|---|---|---|---|---|---|---|---|---|---|---|---|
| Grid | $g=4$ | 1 | 348 | 4 | 0.35 ms | 0.33 ms | 2.44 ms | 0.03 ms | 0.04 ms | 0.04 ms | 0.80 ms |
| Grid | $g=5$ | 1 | 8,742 | 5 | 1.25 ms | 1.58 ms | 13.6 ms | 0.93 ms | 1.49 ms | 5.42 ms | 413 ms |
| Grid | $g=6$ | 1 | $5.9 \times 10^{5}$ | 6 | 7.03 ms | 9.46 ms | 562 ms | 103 ms | 150 ms | 4.45 s | SKIP |
| Grid | $g=7$ | 1 | $1.2 \times 10^{8}$ | 7 | 37.7 ms | 48.1 ms | 7.51 s | 22.4 s | TO | TO | SKIP |
| Grid | $g=8$ | 1 | $6.8 \times 10^{10}$ | 8 | 357 ms | 323 ms | TO | SKIP | SKIP | SKIP | SKIP |
| Tri. grid | $g=4$ | 1 | 458 | 4 | 0.35 ms | 0.97 ms | 6.92 ms | 0.04 ms | 0.06 ms | 0.07 ms | 0.89 ms |
| Tri. grid | $g=5$ | 1 | 16,816 | 5 | 1.58 ms | 6.17 ms | 206 ms | 2.51 ms | 3.16 ms | 15 ms | 500 ms |
| Tri. grid | $g=6$ | 1 | $1.9 \times 10^{6}$ | 7 | 12.8 ms | 56.4 ms | TO | 318 ms | 543 ms | 18.4 s | SKIP |
| Tri. grid | $g=7$ | 1 | $7.6 \times 10^{8}$ | 9 | 149 ms | 390 ms | TO | TO | TO | TO | SKIP |
| Tri. grid | $g=8$ | 1 | $1.1 \times 10^{12}$ | 10 | 3.16 s | 3.51 s | OOM | SKIP | SKIP | SKIP | SKIP |
| Delaunay | $n=20$ | 3 | 32,736 | 5–7 | 1.55 ms | 23 ms | 62.7 ms | 2.31 ms | 2.99 ms | 2.27 ms | 18.1 ms |
| Delaunay | $n=30$ | 3 | $5.4 \times 10^{6}$ | 6–7 | 8.84 ms | 909 ms | 8.29 s (1 TO) | 584 ms | 786 ms | 1.49 s | 17.9 s |
| Delaunay | $n=40$ | 3 | $1.9 \times 10^{9}$ | 7–9 | 35.2 ms | 16.8 s (1 TO) | 4.23 s (2 TO) | 2 SKIP, 1 TO | 2 SKIP, 1 TO | 2 SKIP, 1 TO | SKIP |
| Delaunay | $n=50$ | 3 | $1.4 \times 10^{12}$ | 9–10 | 1.8 s | 9.13 s (2 TO) | TO | SKIP | SKIP | SKIP | SKIP |
| Delaunay | $n=60$ | 3 | $1.2 \times 10^{14}$ | 8–10 | 4.02 s | TO | TO | SKIP | SKIP | SKIP | SKIP |
| Sparse Del. | $n=20$ | 3 | 149 | 3 | 0.22 ms | 0.55 ms | 2.15 ms | 0.03 ms | 0.03 ms | 0.11 ms | 14.1 ms |
| Sparse Del. | $n=30$ | 3 | 2,006 | 3 | 0.26 ms | 1.22 ms | 2.99 ms | 0.36 ms | 0.34 ms | 13.3 ms | 12.8 s |
| Sparse Del. | $n=40$ | 3 | 46,941 | 3–5 | 0.60 ms | 230 ms | 23.9 ms | 10.9 ms | 11.8 ms | 5.19 s | SKIP |
| Sparse Del. | $n=50$ | 3 | $1.0 \times 10^{6}$ | 4 | 0.92 ms | 115 ms | 29.1 ms | 287 ms | 319 ms | TO | SKIP |
| Sparse Del. | $n=60$ | 3 | $5.1 \times 10^{5}$ | 4–5 | 1.27 ms | 572 ms | 21.5 ms | 116 ms | 155 ms | TO | SKIP |

Note: Tri. grid, triangulated grid; Sparse Del., sparse Delaunay; Nets, number of networks; MCs, median number of minimal cuts; Width, TD-BAT decomposition width (range over the replicates). Status codes as in Table 7.

In this campaign TD-BAT recorded the lowest runtime on 31 of the 40 networks, TSK on 5, PS on 2 and CSE on 1. The eight networks on which TSK, PS or CSE was fastest had at most 38,303 cuts, and on them TD-BAT was at most 1.3 ms slower. FBS-best recorded the lowest runtime on the $8 \times 8$ square grid (323 versus 357 ms). Single-run gaps of 1 ms or less do not establish stable rankings. On 12 instances requiring at least 0.1 s for TSK, TD-BAT was 15–752 times faster (median 130). FBS-best finished 34 at 0.91–4,338 times TD-BAT’s time (median 18.2), faster only on the $4 \times 4$ and $8 \times 8$ square grids. Graphillion finished 27 at 6.2–3,092 times TD-BAT’s time (median 36.8), and was slower on all 68 jointly finished instances across Sets A–E. Graphillion was faster than FBS-best on sparse Delaunay networks with $n \geq 40$; FBS-best was faster on grids. TSK was faster than node-based BAT whenever both finished.

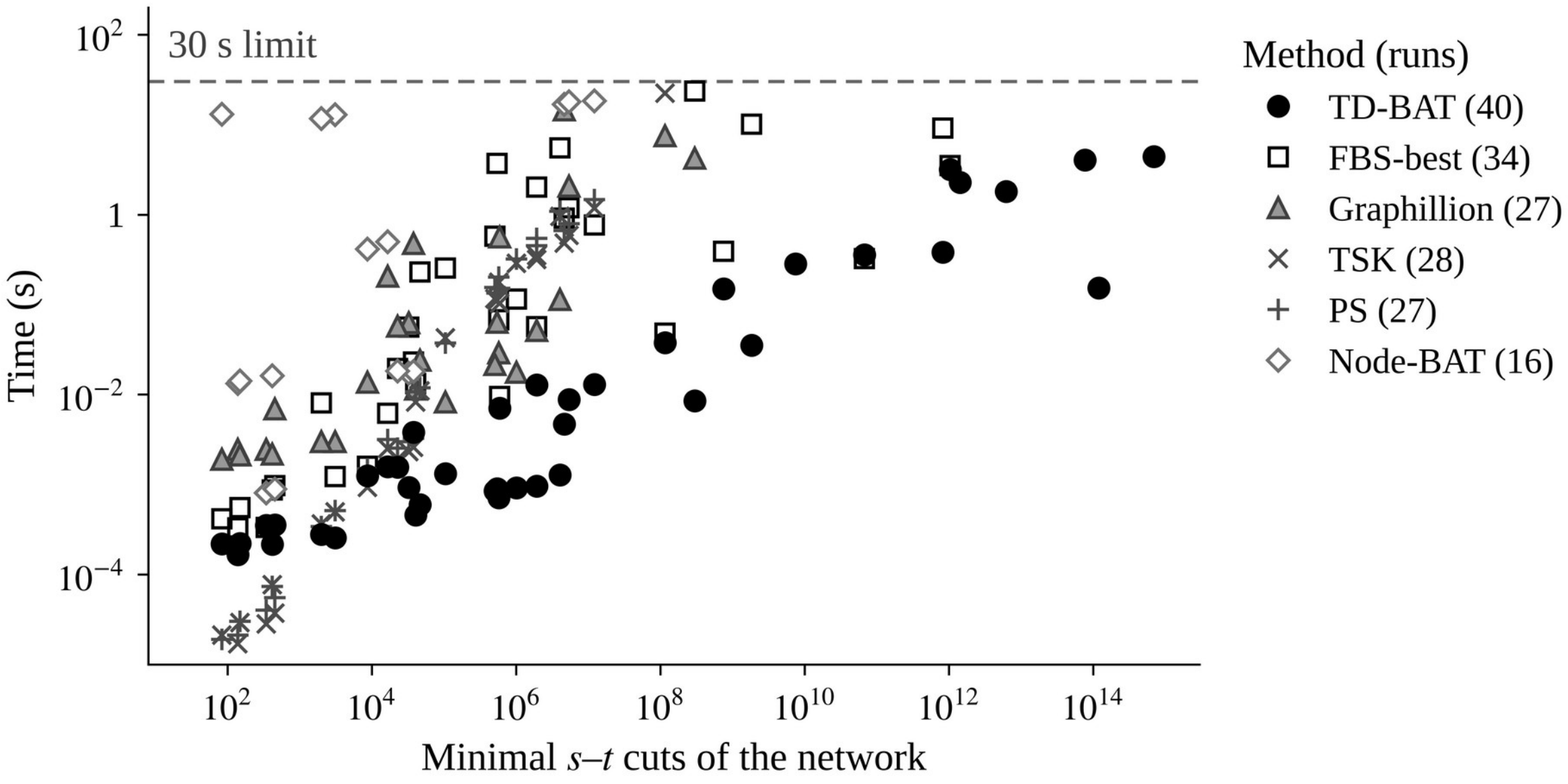

**Figure 2.** Runtime versus minimal-cut count for all completed runs of the six methods shown on Set A (log–log scale).

**Width and Join work.** Set A widths were 3–10; TD-BAT took at most 0.38 s through width 9, and every run above 1 s had width 10. Across 92 finished Sets A–E runs, time followed Join comparisons (Figure 3; log–log correlation 0.98 over the 51 runs of 1 ms or more) much more closely than cut count (correlation 0.06). Large cut counts and widths can coexist. Breadth-first orders were narrower than min-fill on square grids with $g = 7$–$11$.

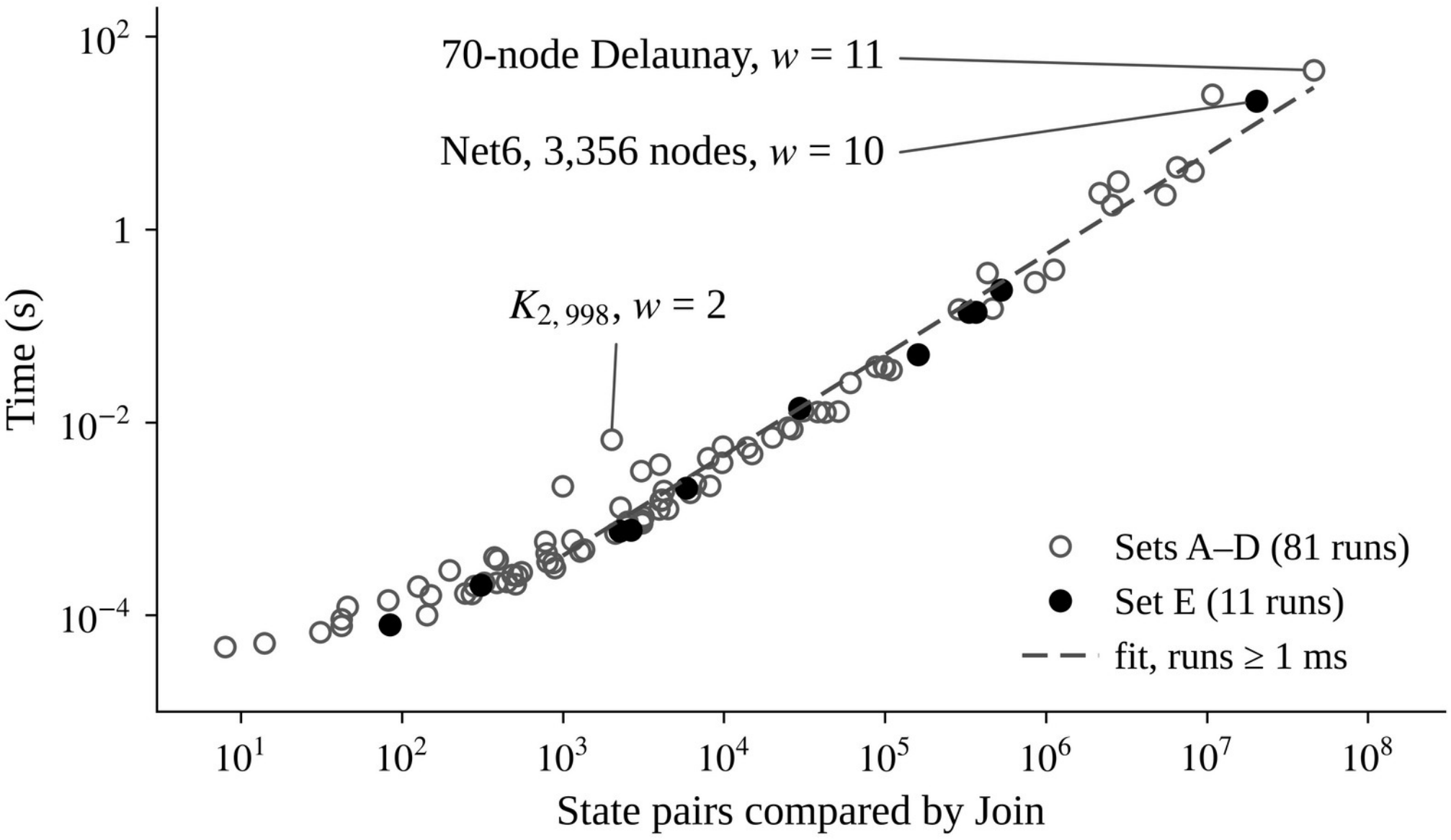

**Figure 3.** Wall-clock time of the 92 finished TD-BAT count runs on Sets A–E against the number of state pairs compared by Join (log–log). The dashed line is the least-squares fit of log time on log pairs (slope 1.04); $w$, decomposition width.

### 6.3. Larger Synthetic Networks, Power Grids, and Road and Water Networks

Table 9 reports one instance per size in Sets B–D and a second 200-node sparse Delaunay network ($r=1$) counted by Graphillion.

Of four attempted Set C instances of width 11–12, TD-BAT counted the 70-node Delaunay triangulation (45 s; poly mode ended with OOM) and stopped on the other three. FBS-best was 1.1–1.5 times faster on the $9 \times 9$ and $10 \times 10$ square grids and completed the $11 \times 11$ grid, but timed out on trees with $n \geq 1,000$, where all candidate frontiers stay wide, on Delaunay networks and on the IEEE 118- and 300-bus systems. Graphillion counted the trees, $K_{2,998}$, two of three 200-node sparse Delaunay networks and the IEEE systems through 118 buses, but no square grid from $9 \times 9$ onward.

Table 10 reports Set E; $m$ includes parallel links.

TD-BAT finished 11 of the 12 networks, FBS-best 5 and Graphillion 6. Anaheim (width 19) hit the state limit of TD-BAT after 79 s. TD-BAT took 14–235 ms on the Berlin districts and 21 s on Net6. The non-planar Berlin districts and Net6 (widths 8–10) illustrate TD-BAT’s applicability beyond planar networks (Section 4.3).

**Table 9.** Larger synthetic networks (Sets B and C) and power grids (Set D).

| Network | $n$ | $m$ | Width | MCs | TD-BAT | Poly mode | FBS-best (order, frontier) | Graphillion |
|---|---|---|---|---|---|---|---|---|
| Random tree | 10,000 | 9,999 | 1 | 36 | 36.5 ms | 43.6 ms | TO (dfs, 106) | 68.1 s |
| $K_{2,h}$, $h=998$ | 1,000 | 1,996 | 2 | $2.7 \times 10^{300}$ | 6.62 ms | 6.71 ms | OVF (mf, 3) | 474 ms |
| Ladder, $\ell=500$ | 1,000 | 1,498 | 2 | $2.5 \times 10^{5}$ | 5.49 ms | 267 ms | 3.25 ms (mf, 3) | 133 ms |
| Square grid $9 \times 9$ | 81 | 144 | 9 | $1.2 \times 10^{14}$ | 2.4 s | 4.56 s | 2.12 s (bfs, 10) | TO |
| Square grid $10 \times 10$ | 100 | 180 | 10 | $5.8 \times 10^{17}$ | 25.1 s | 38.9 s | 16.8 s (bfs, 11) | SKIP |
| Square grid $11 \times 11$ | 121 | 220 | 11 | $8.7 \times 10^{21}$ (FBS-best) | TO | – | 93.7 s (bfs, 12) | SKIP |
| Square grid $12 \times 12$ | 144 | 264 | – | – | SKIP | – | TO (bfs, 13) | SKIP |
| Delaunay | 70 | 195 | 11 | $1.5 \times 10^{17}$ | 44.9 s | OOM | TO (bfs, 15) | TO |
| Delaunay | 80 | 225 | 12 | – | TO | – | SKIP | SKIP |
| Delaunay | 100 | 282 | – | – | SKIP | – | SKIP | SKIP |
| Sparse Delaunay ($r=0$) | 100 | 150 | 5 | $4.3 \times 10^{9}$ | 1.86 ms | 2.61 ms | 19.3 s (bfs, 14) | 448 ms |
| Sparse Delaunay ($r=0$) | 200 | 300 | 6 | $5.0 \times 10^{20}$ | 25.7 ms | 454 ms | TO (bfs, 31) | TO |
| Sparse Delaunay ($r=1$) | 200 | 300 | 6 | $1.5 \times 10^{21}$ | 12.7 ms | 262 ms | TO (bfs, 21) | 7.73 s |
| Sparse Delaunay ($r=0$) | 500 | 750 | 12 | – | OOM | – | SKIP | SKIP |
| IEEE 14-bus | 14 | 20 | 2 | 67 | 0.10 ms | 0.14 ms | 0.15 ms (dfs, 5) | 1.43 ms |
| IEEE 30-bus | 30 | 41 | 3 | 1,345 | 0.21 ms | 0.24 ms | 17.1 ms (bfs, 10) | 2.73 ms |
| IEEE 39-bus | 39 | 46 | 3 | 582 | 0.44 ms | 0.43 ms | 19.3 ms (bfs, 10) | 3.66 ms |
| IEEE 57-bus (non-planar) | 57 | 78 | 5 | $1.1 \times 10^{7}$ | 1.05 ms | 1.32 ms | 3.21 s (bfs, 13) | 301 ms |
| IEEE 118-bus | 118 | 179 | 4 | $1.8 \times 10^{12}$ | 1.96 ms | 2.78 ms | TO (bfs, 20) | 65.3 ms |
| IEEE 300-bus (non-planar) | 300 | 409 | 7 | $4.5 \times 10^{21}$ | 38.2 ms | 836 ms | TO (bfs, 23) | TO |

Note: Width, TD-BAT decomposition width; Poly mode, time of TD-BAT in poly mode; bfs, dfs and mf, breadth-first, depth-first and min-fill orders; frontier, full frontier width of FBS-best’s edge order; –, not available. Status codes as in Table 7.

**Table 10.** Public road and water network models (Set E).

| Network | Type | $n$ | $m$ | Planar | Width | MCs | TD-BAT | Poly mode | FBS-best | Graphillion |
|---|---|---|---|---|---|---|---|---|---|---|
| Sioux Falls | road | 24 | 38 | yes | 5 | 14,477 | 0.76 ms | 1.01 ms | 12.8 ms | 33.1 ms |
| Eastern Massachusetts | road | 74 | 129 | yes | 5 | $1.9 \times 10^{8}$ | 2.08 ms | 3.49 ms | 86.3 s | 388 ms |
| Berlin-Friedrichshain | road | 200 | 284 | yes | 6 | $4.0 \times 10^{18}$ | 14 ms | 102 ms | TO | 49.7 s |
| Berlin-Prenzlauerberg | road | 312 | 404 | yes | 8 | $1.0 \times 10^{25}$ | 139 ms | 2.34 s | TO | OOM |
| Berlin-Tiergarten | road | 333 | 492 | no | 8 | $7.2 \times 10^{32}$ | 138 ms | 6.34 s | TO | OOM |
| Berlin-Mitte | road | 361 | 500 | no | 8 | $5.3 \times 10^{32}$ | 235 ms | 5.23 s | TO | OOM |
| Anaheim | road | 378 | 568 | no | 19 | – | OOM | – | TO | OOM |
| EPANET Net1 | water | 11 | 13 | yes | 2 | 17 | 0.08 ms | 0.11 ms | 0.08 ms | 1.16 ms |
| EPANET Net2 | water | 36 | 40 | yes | 2 | 31 | 0.20 ms | 0.25 ms | 0.27 ms | 2.68 ms |
| EPANET Net3 | water | 97 | 118 | yes | 3 | $1.8 \times 10^{5}$ | 0.75 ms | 1.23 ms | 104 ms | 10.6 ms |
| KY10 | water | 935 | 1,061 | yes | 7 | $5.1 \times 10^{31}$ | 50.6 ms | 996 ms | TO | OOM |
| Net6 | water | 3,356 | 3,892 | no | 10 | $6.5 \times 10^{134}$ | 21.4 s | TO | TO | OOM |

Note: Width, TD-BAT decomposition width; Poly mode, time of TD-BAT in poly mode; –, not available. Status codes as in Table 7.

### 6.4. Cut-Size Distribution and the Unreliability Bound

Poly mode cost 1.5–4.1 times a count (median 2.7) on the 14 Set A instances with count time at least 10 ms, and up to 46 times on the Berlin districts (largest MCs: 69–133 links). It completed all counted Sets D–E instances except Net6 (TO); Table 11 summarises $F_G(z)$.

**Table 11.** Summary of the cut-cardinality polynomial $F_G(z)$ for Sets D and E.

| Network | MCs | $\lambda$ | $a_\lambda$ | Largest MC | Mean MC size |
| --- | --- | --- | --- | --- | --- |
| IEEE 14-bus | 67 | 1 | 1 | 6 | 4.6 |
| IEEE 30-bus | 1,345 | 1 | 1 | 10 | 7.3 |
| IEEE 39-bus | 582 | 1 | 3 | 7 | 5.1 |
| IEEE 57-bus | $1.1 \times 10^{7}$ | 2 | 13 | 21 | 15.0 |
| IEEE 118-bus | $1.8 \times 10^{12}$ | 1 | 2 | 48 | 36.6 |
| IEEE 300-bus | $4.5 \times 10^{21}$ | 1 | 3 | 84 | 62.0 |
| Sioux Falls | 14,477 | 2 | 2 | 16 | 11.8 |
| Eastern Massachusetts | $1.9 \times 10^{8}$ | 1 | 1 | 46 | 30.9 |
| Berlin-Friedrichshain | $4.0 \times 10^{18}$ | 1 | 1 | 69 | 49.9 |
| Berlin-Prenzlauerberg | $1.0 \times 10^{25}$ | 1 | 8 | 81 | 58.9 |
| Berlin-Tiergarten | $7.2 \times 10^{32}$ | 2 | 1 | 133 | 88.4 |
| Berlin-Mitte | $5.3 \times 10^{32}$ | 1 | 1 | 107 | 77.5 |
| EPANET Net1 | 17 | 1 | 2 | 4 | 2.9 |
| EPANET Net2 | 31 | 1 | 14 | 3 | 1.8 |
| EPANET Net3 | $1.8 \times 10^{5}$ | 1 | 11 | 20 | 12.6 |
| KY10 | $5.1 \times 10^{31}$ | 1 | 32 | 100 | 69.5 |

Note: $\lambda$, minimum cut size; $a_\lambda$, number of minimum cuts; sizes in links.

For minimum cut size 1, $a_\lambda$ counts single-link failures disconnecting the terminals: five of six power grids, four of six road districts, and every water model in Table 11 have such cuts; KY10 has 32 such pipes isolating the farthest demand node. Locating these links requires a separate step, such as maximum flow followed by minimum-cut enumeration [19].

**The unreliability bound.** Enumerating $2^m$ link states on the bridge, IEEE 14-bus system and $4 \times 4$ grid with equal $q$ gave maximum overestimates by $F_G(q)$ of 3.8% at $q = 0.1$, 0.026% at $q = 0.01$ and 0.00025% at $q = 0.001$. Table 12 compares $H_G(\boldsymbol{q})$ with Monte Carlo estimates at base ($\rho = 1$) and five-fold exposure ($\rho = 5$) for Set E’s length-based $q_e$, replacing $q_e$ by $1 - (1 - q_e)^\rho$.

**Table 12.** Bound $H_G(\boldsymbol{q})$ and Monte Carlo estimates of $U_{st}(\boldsymbol{q})$ for Set E.

| Network | $H_G(\boldsymbol{q})$, $\rho=1$ | $U_{st}$, Monte Carlo, $\rho=1$ | $H_G(\boldsymbol{q})$, $\rho=5$ | $U_{st}$, Monte Carlo, $\rho=5$ |
| --- | --- | --- | --- | --- |
| Sioux Falls | $2.782 \times 10^{-4}$ | $(2.860 \pm 0.169) \times 10^{-4}$ | $7.045 \times 10^{-3}$ | $(6.850 \pm 0.082) \times 10^{-3}$ |
| Eastern Massachusetts | 0.01235 | 0.01229 ± 0.0001 | 0.06603 | 0.06527 ± 0.0002 |
| Berlin-Friedrichshain | $7.101 \times 10^{-3}$ | $(7.207 \pm 0.085) \times 10^{-3}$ | 0.05159 | 0.05025 ± 0.0002 |
| Berlin-Prenzlauerberg | 0.06987 | 0.06779 ± 0.0003 | 0.4734 | 0.3679 ± 0.0005 |
| Berlin-Tiergarten | $1.074 \times 10^{-3}$ | $(1.075 \pm 0.033) \times 10^{-3}$ | 0.04386 | 0.03618 ± 0.0002 |
| Berlin-Mitte | 0.02727 | 0.02723 ± 0.0002 | 0.1762 | 0.1638 ± 0.0004 |
| Anaheim | OOM | 0.06777 ± 0.0003 | OOM | 0.2985 ± 0.0005 |
| EPANET Net1 | 0.03015 | 0.03008 ± 0.0002 | 0.1523 | 0.1464 ± 0.0004 |
| EPANET Net2 | 0.1921 | 0.1766 ± 0.0004 | 0.9407 | 0.6288 ± 0.0005 |
| EPANET Net3 | 0.3902 | 0.3654 ± 0.0005 | 1.264 | 0.9023 ± 0.0003 |
| KY10 | 1.432 | 0.7766 ± 0.0004 | 7.039 | 0.99962 ± 0.00002 |
| Net6 | 0.9019 | 0.6012 ± 0.0005 | 5.89 | 0.99520 ± 0.00007 |

Note: Monte Carlo estimates from $10^6$ samples; ± values are one standard error. $\rho$, exposure factor: $q_e$ is replaced by $1-(1-q_e)^{\rho}$. OOM, stopped by the state limit.

At base probabilities, $H_G(\boldsymbol{q})$ differed by at most 3.1% from six road-network Monte Carlo point estimates ($U_{st}$: 0.03–7%), within 1.3 standard errors on five districts. These discrepancies are not true-error bounds: Sioux Falls had 286 failures in $10^6$ samples, with standard error 5.9% of its estimate. At five-fold exposure, $H_G(\boldsymbol{q})$ exceeded estimates by 1–29%. Water networks’ long pipe series give unreliability of 3–78% at $\rho=1$; the bound is loose or exceeds 1 beyond Net1. $H_G(\boldsymbol{q})$ is most useful when cut-failure events overlap little, as in the base road scenarios, and when failures are rare, which is where Monte Carlo needs the most samples. Weight mode took at most 0.17 s on roads and 20 s on Net6.

## 7. Discussion

Tree decompositions accommodate trees, dangling branches and irregular infrastructure separators; frontier sweeps suit square grids but depend on the widest edge-order layer. These observations concern only the two tested frontier codes and their stated settings.

**Engineering interpretation.** Counts indicate whether enumeration is feasible. Writing out every cut takes any method time at least proportional to the number of cuts, and as much space if the list is kept. TSK reached about $10^7$ cuts per second on the 30-node Delaunay networks (Table 8). At that rate the $6.9 \times 10^{14}$ cuts of the 60-node Delaunay network with the most cuts would take about two years to write, and at one 64-bit word per cut they would occupy about 5.6 petabytes. The cut-size distribution determines $F_G(q)$ and the leading small-probability unreliability for equal link probabilities, but omits cut overlaps and therefore does not determine the full function. Tightness of $H_G(\boldsymbol{q})$ requires limited overlap of cut-failure events; rare disconnection alone does not ensure this.

**Practical choice.** Width is cheap to compute and included in the timings. The results suggest trying TD-BAT at width at most 10, since all such instances completed; also testing frontier codes on wider grid-like networks; and using TSK or PS for known low-count cases (Section 6.2). Poly mode cost up to 49 times a count (the 1,000-node ladder); weight mode cost 0.7–1.7 times on Set E.

**Limitations.** Some width-11–12 instances exceeded 120 s or $2 \times 10^7$ states; Anaheim has width 19. Non-crossing planar states [47] could reduce the Bell-number state space. FBS-best is the author’s implementation and Graphillion used its default edge order; other packages, orders or settings may perform better. Fourteen of 92 TD-BAT counts, including six Set A Delaunay networks, three Berlin districts, KY10 and Net6, lack independent counts; they rely on the correctness reasoning in Section 4.3 and checks in Section 6.1. The bound $H_G(\boldsymbol{q})$, computed in long double, is uncertified, can be loose at high unreliability, and was compared with Monte Carlo point estimates. Each network uses one terminal pair and each run was timed once; reliability calculations assume independent two-state links and illustrative probabilities on the simplified topologies of Section 5.1. Correlated failures, which can change system reliability substantially [50], are outside this model.

## 8. Conclusions

TD-BAT combines local binary enumeration and separator connectivity to count minimal $s$–$t$ cuts exactly, with separate modes for their size distribution and a heterogeneous unreliability bound. It counted all 40 planar benchmark networks and 11 of the 12 public road and water models without listing cuts; practical cost followed width and Join work, with FBS-best remaining competitive on square grids.

Future work includes non-crossing planar states [47], arc-state sub-BATs for exact $s$–$t$ reliability in one pass, and block decomposition to reuse computations across terminal pairs.

## Data and Code Availability

The code, generated instances and campaign results are provided to the editor and reviewers as supplementary material (TDBAT_MC_v7_10_zenodo.zip) and will be deposited in Zenodo with a public DOI upon acceptance. The package contains all eight methods and validation codes; benchmark generators and seeds; the skip list; per-run CSV results; scripts reproducing the tables and figures; and download URLs and SHA-256 checksums for the third-party MATPOWER, Transportation Networks for Research and EPANET sources. The road instances derived from the Transportation Networks for Research repository are rebuilt from those files rather than redistributed. The package Makefile rebuilds instances, runs correctness checks and reruns the campaign. Software, compiler and hardware settings are given in Sections 5.2 and 5.3.

## Author Contributions

Wei-Chang Yeh: Conceptualization, Methodology, Software, Validation, Formal analysis, Investigation, Data curation, Writing – original draft, Writing – review & editing, Visualization, Project administration, Funding acquisition.

## Acknowledgments

This work was supported in part by the National Science and Technology Council (NSTC), Taiwan, R.O.C., under grant nos. NSTC 114-2221-E-007-123-MY3 and NSTC 113-2221-E-007-117-MY3.

## Declaration of Interests

The author declares no known competing financial interests or personal relationships that could have appeared to influence the work reported in this paper.

## Declaration of Generative AI and AI-Assisted Technologies in the Manuscript Preparation Process

During the preparation of this work the author used Claude (Anthropic) to help draft and copy-edit text and to assist with computational scripting and the generation of figures and result tables. After using this tool, the author reviewed and edited the content as needed and takes full responsibility for the content of the published article.